\documentclass{mem}
\usepackage{natbib}
\usepackage{txfonts}
\usepackage{balance}
\usepackage{graphicx}
\usepackage{flushend}
\usepackage[breaklinks,pdftex]{hyperref}
\idline{75}{1}
\begin{document}
\def\teff{$T\rm_{eff }$}
\def\kms{$\mathrm {km s}^{-1}$}

\title{On the nature of the transient gamma-ray source associated with a protostar}

\author{
M. V. \,del Valle\inst{1} 
\and G. \,Cassoli Capellini\inst{1}
          }

\institute{
Instituto de Astronomia, Geofísica e Ciências Atmosféricas, Universidade de São Paulo, Rua do Matão 1226, CEP: 05508-090, São Paulo -- SP, Brazil\\
\email{mvdelvalle@usp.br}\\
}

\authorrunning{del Valle \& Capellini}

\titlerunning{Transient gamma rays from a protostar}

\date{Received: XX-XX-XXXX (Day-Month-Year); Accepted: XX-XX-XXXX (Day-Month-Year)}

\abstract{Recently, gamma-ray emission detected by {\it Fermi}-LAT was reported positionally coincident with the star-forming region NGC\,2071\,IR. The high-energy radiation was claimed to be associated with mega-flares known to occur in protostars. The source, detected at energies $\sim 100$\,GeV, is transient, and was only detectable during the first 2 out of 14 years of available data. In this work, we study the nature of this source. First, we analyze the region of interest. Then we discuss different scenarios capable of producing the detected peculiar spectral energy distribution and the time scale reported. We conclude that the emission must be hadronic, where pion decay is the preferable radiation mechanism. We propose two possible scenarios for the high-energy production: a localized scenario where the activity occurs in a region within the flare site, and an extended scenario where particles emit in a larger volume, in the surrounding region. We conclude that this last case is the most favored one.   

}
\maketitle{}

\section{Introduction}\label{sec:intro}

Recently, \citet{Filocomo} investigated the {\it Fermi}-LAT sources 1FGL/2FGL J0547.1+0020c and 3FGL J0546.4+0031c, from the first three point source catalogs \citep{Abdo2010,Nolan2012,Acero2015}, respectively. The position of the source coincides with the star forming region NGC\,2071\,IR. According to the analysis made by the authors, the gamma rays have probably been produced in a low-mass protostellar object, i.e. a T Tauri star, during a mega-flare event. T Tauri stars produce flares associated with magnetic activity, similar to the phenomenology observed in the Sun, but in the protostars these events are more powerful and more frequent.  

Magnetic reconnection has been strongly associated with particle acceleration, mainly due to observations of the Sun. The powerful flaring activity in protostellar objects might also produce high-energy particles. The idea that T Tauri stars could be gamma-ray emitters was first introduced by \citet{delValle2011}. In this work the authors developed a model in which relativistic particles accelerated in a reconnection event produce gamma rays up to $\sim 10\,$TeV of hadronic nature. The theoretical predictions were confirmed by the discovery of \citet{Filocomo}. 

In this work, we aim to analyze the nature of this {\it Fermi}  source recently associated with a protostar.  In the next Section we describe the observation and the localization of the source. On Section\,\ref{sec:natur}
we discuss the nature of the observed emission and on Section\,\ref{sec:sed} we analyze the observed spectral energy distribution. Finally, in Section\,\ref{sec:final} we present a summary and offer our conclusions.


\section{The observation}\label{sec:obser}
%
\citet{Filocomo} analyzed a {\it Fermi} source (1FGL/2FGL J0547.1+0020c and 3FGL J0546.4+0031c) that positionally coincides with the star-forming region NGC\,2071\,IR, listed in the first three versions of the {\it Fermi} catalog of point sources, corresponding to 1, 2 and 4 years of observations, respectively. The flux of the source became less intense over the subsequent editions of the catalog. 
The authors performed a dedicated analysis of the {\it Fermi-}LAT data in the region of NGC\,2071, center in the 2FGL source position, inside a region of interest of radius $r_{\rm ROI} = 20^{\circ}$. As a result they detected a new source centered on (RA, Dec.) = ($86^{\circ}.518\pm0^{\circ}.161$, $0^{\circ}.013\pm0^{\circ}.0161$) which we call \emph{FS-NGC2071}. The source has a flux of $F_{\rm FS-NGC2071} = 1.86 \pm 0.08\times10^{-11}\,{\rm erg}\,{\rm cm}^{-2}{\rm s}^{-1}$, in the energy range  100\,MeV$<E<$300\,GeV, corresponding to $L_{\rm FS-NGC2071} = 4.1\times10^{32}$ for a source located at NGC\,2071\,IR.

\begin{figure}[t!]
\begin{center}   
\resizebox{0.8\hsize}{!}{\includegraphics[clip=true]{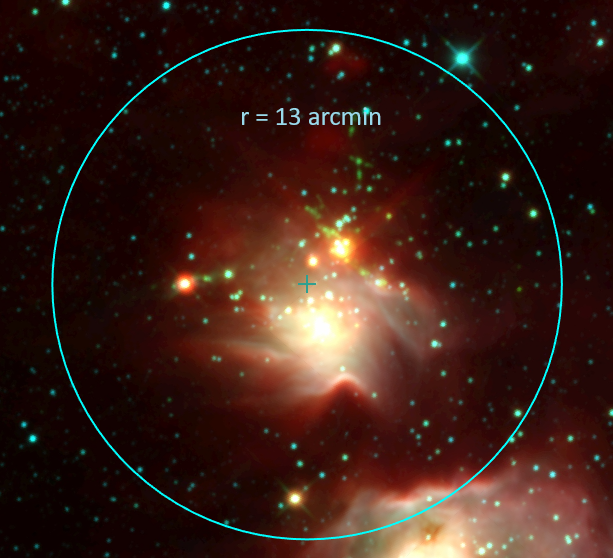}}
\resizebox{0.9\hsize}{!}{\includegraphics[clip=true]{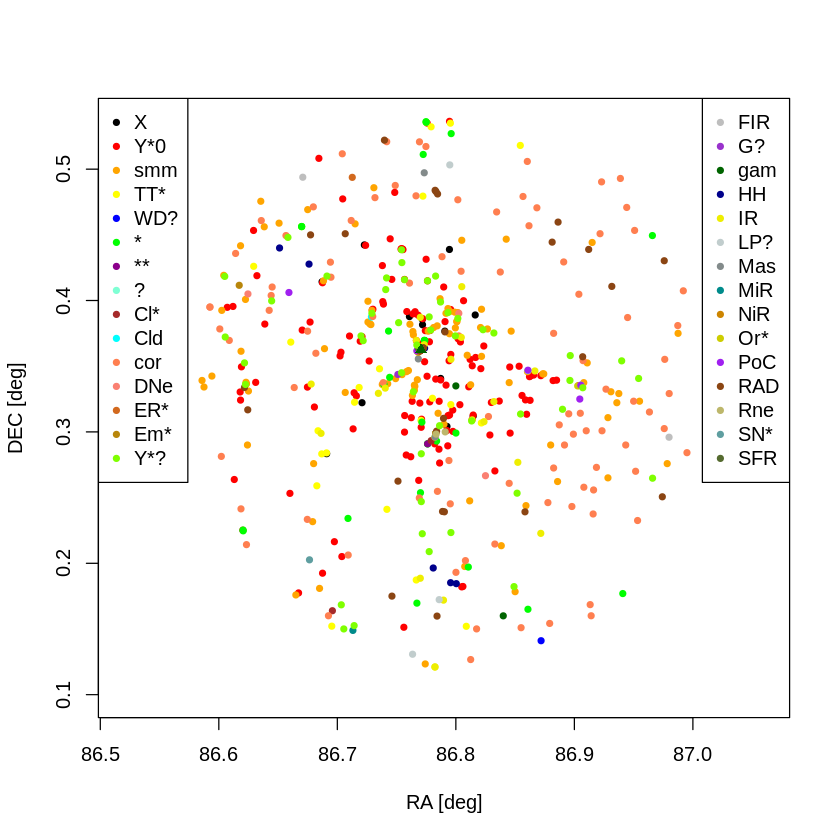}}
\caption{{\it Top:} Circle containing the {\it Fermi} source 2FGL J0547.1+0020c over a composite infrared image. {\it Bottom:} Known sources located inside the circle enclosing the gamma-ray source, the colors differentiate the source classes. See the text for further details.}
\end{center}
\label{fig1}
\end{figure}

NGC\,2071\,IR is an intermediate-mass star-forming region located in the Orion B molecular cloud, at ca. 4' north to the optical reflection nebula NGC\,2071 \citep{Cheng_2022}. The inferred distance, from Gaia Data Release 2, is $d \sim 430.4\,$pc \citep{Tobin2020}. The region of radius $r = 13'$ enclosing the source 2FGL J0547.1+0020c is shown in Figure\,\ref{fig1}. The upper plot shows the $r = 13'$ circle over the composite Wide-field Infrared Survey Explorer (WISE) image, the reflection nebula stands out (this plot was produced using the tool \textsc{Aladine Lite}, \citet{2022ASPC..532....7B}). The bottom plot shows the 536 known sources inside the region, each color indicates the 30 different types of source. The position of the source 2FGL J0547.1+0020c is indicated by the dark-green triangle. For producing this plot we made use of the \textsc{SIMBAD} database \citep{Wenger}.

\citet{Filocomo} further analyzed 14 years of {\it Fermi} data available within the region of interest. They found that the source was detected only during the first 1.75\,yr of observation. Given the energetics and uniqueness of the event it was proposed that the emission was produced during a \emph{mega-flare} \citep{Getman2021Model}. Within this time frame, and assuming that the gamma-ray emission was produced by one of the 58 T Tauri stars known inside the error ellipse, the possibility of one source to produce only one flare was found to be 93.5\%, in consistence with what is observed. The authors estimated a minimum energy at X-rays of the mega-flare responsible for the gamma-ray source of $E_{\rm X}\sim 5\times10^{37}$\,erg (see \citet{Filocomo} for more details).

\section{The nature of \emph{FS-NGC2071}  }\label{sec:natur}
The maximum photon energy from the source \emph{FS-NGC2071} is around $E_{\gamma, {\rm max}}\sim300$\,GeV. The mechanism involved in the acceleration of the high-energy particles responsible for the gamma emission must be efficient enough to produce particles with at least 300\,GeV. If the emission was produced during a flaring state, the particle acceleration should be related to the magnetic activity in the protostar. Magnetic reconnection is associated with the production of high-energy particles. Following \citet{delValle2011}, we use the following expression for the acceleration time for a particle of energy $E$, in a magnetic field $B$:
\begin{equation}
    t_{\rm{acc}} = \eta \sqrt{\frac{3}{2}}\frac{E}{B\,c\,q},
    \label{tacc}
\end{equation}
where the acceleration efficiency is $\eta \propto ({v_{\rm rec}}/{c})^2$. The reconnection velocity is taken as a fraction of the Alfvén velocity $v_{\rm a} = \sqrt{(B^2/(4\pi n m_p)}$, with $n$ the number density. Reconnection events can induce strong shocks with $v \sim v_{\rm rec}$, where particles can also be accelerated \citep[e.g.,][]{Aschwanden2008}.
In this context, magnetic fields are expected to be strong, and electrons would lose energy by synchrotron radiation very efficiently, halting particle acceleration. In this case, the maximum attainable energy for electrons is given by:
\begin{equation}
E^{e}_{\rm max} \sim 6 \left( \frac{B}{200\,{\rm G}} \right)^{1/2}\left( \frac{n}{10^{11}\,{\rm cm}^{-3}} \right)^{-1/2} \,{\rm GeV}.    
\end{equation}
For typical values of density and magnetic field in the magnetosphere of T Tauri stars \citep{FeigelsonMontmerle} the maximum energy is too low, and this continues to be true for extremely high magnetic field values. We can conclude then that the emission from  \emph{FS-NGC2071} is of hadronic nature.

Solar flares related to magnetic reconnection events are detected at gamma rays by the {\it Fermi-}LAT, at $E>30\,$MeV during long duration solar flares \citep[e.g.,][]{2021ApJS..252...13A}. The Sun presents a unique opportunity to study particle acceleration in flares. The emission in these gamma-flares is also of hadronic nature, consistent with the decay of neutral pions. Two scenarios have been proposed for explaining these flares in the Sun: a localized scenario in which the particles are accelerated in coronal loops and a more \emph{extended} scenario in which the particles are accelerated in events (like shocks for example) related to coronal mass ejections \citep[e.g.,][]{Winter}. We analyze both scenarios to explain the source \emph{FS-NGC2071}. 

In both cases the most efficient hadronic radiation mechanism is proton-proton inelastic collisions. The efficiency of gamma-ray production through pion decay can be estimated as $\tau_{pp} = \sigma_{pp}\,n\,l$ \citep[e.g.,][]{2004vhec.book.....A}, where $\sigma_{pp}$ is the proton-proton cross-section and $l$ a typical scale of the system. 

For the \emph{localized} scenario we can use the condition that $E_{\rm X}\sim 5\times10^{37}$\,erg, assuming that the X-rays are produced by Bremsstrahlung of the hot plasma involved in the reconnection event, and that the gamma rays are produced in the same region. For $n \sim 10^{11}\,$cm$^{-3}$, we obtained an emitting volume a linear size $l \sim 3\times 10^{11}\,$cm; we use a temperature of $T = 10^{7}\,$K. The obtained size is in agreement with the fact that magnetic structures in mega-flares are much larger than the size of the star \citep{Getman2021Model}. Considering that the gamma rays are produced in the same region, the efficiency is $\tau_{pp} \sim 10^{-3}$.


For the \emph{extended scenario} the accelerated protons are expected to escape and emit when interacting with the very dense ambient medium of NGC\,2071\,IR. From high-resolution far-infrared observations of the region \citet{1990ApJ...364..164B} inferred $n = 8\times10^{6}$\,cm$^{-3}$ in a region of size $l \sim 10\,$pc. In this case,  the efficiency for gamma-ray production is $\tau_{pp} \sim 7.2$. 

\section{The spectral energy distribution}\label{sec:sed}

\begin{figure}
\resizebox{\hsize}{!}{\includegraphics[clip=true]{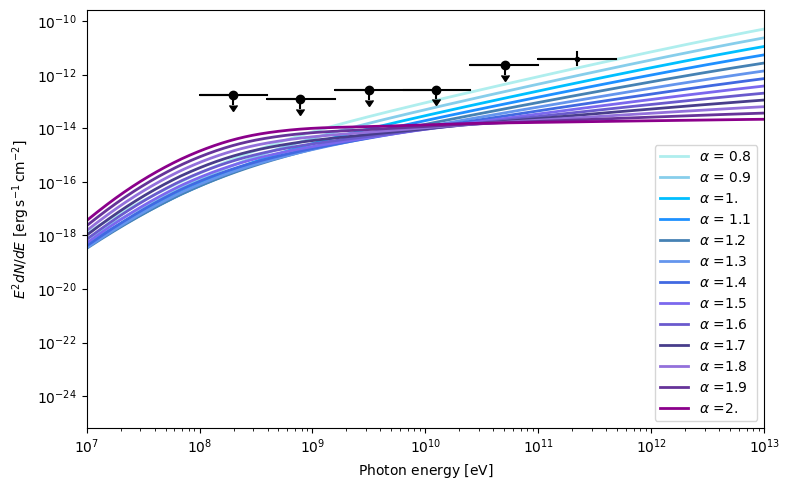}}
\caption{Gamma-ray emission curves produced by protons of injection power-law index $\alpha$, through pion decay. The spectral energy distribution from \emph{FS-NGC2071} is also shown. Arrows indicate upper limits.}
\label{fig:sed}
\end{figure}

In Figure,\ref{fig:sed} we show the spectral energy distribution (SED) of the source \emph{FS-NGC2071}, reported by \citet{Filocomo}. The arrows indicate upper limits. The spectrum is rather peculiar because the detection is only significant at energies above 100\,GeV. Assuming that the lack of detection at the lowest energies is due to physical reasons, we discuss the possible situations in which a similar spectrum could be produced. One possibility is that the distribution of the high-energy protons responsible for the emission naturally produce the detected SED. A second possibility is that the low-energy portion of the spectrum suffers absorption. The third possibility is that the distribution of the high-energy protons responsible for the emission is modified by propagation effects.   

The mechanisms for particle acceleration in both shocks and magnetic reconnection events produce power-law distributions on the energy of the particles. Adopting a particle distribution $N_p \propto E^{-\alpha}$ we varied the index from 0.8 to 2 and computed the expected emission from pion-decay. The result is plotted in Figure,\ref{fig:sed}, we note that the values of $\alpha$ between 0.8 to 1.1 better fit the observed spectrum respecting the upper limits. We note that other particle distributions, apart from a power law in energy, may arise from magnetic reconnection events that we do not discuss here. 

A canonical power-law distribution with $\alpha = 2$ is possible if the emission in the energy region $0.1<E<100$\,GeV is suppressed. Pair creation in a soft photon field can absorb the gamma rays, producing this flux suppression. Considering a gamma-ray photon of energy $E_{\gamma} = 10\,$GeV, the maximum absorption is produced by a target photon of energy $\epsilon \sim 90\,$eV. Ultraviolet sources of radiation in this system can have multiple origins. For example, from the hot plasma responsible for the X-ray emission during the mega-flare, or from electrons accelerated in the event emitting synchrotron radiation; another possibility is from the protostar it self, or from the collective photon field from the star-forming region.  The fact that intermediate-mass stars emit substantially more UV photons than low-mass ones and that they form in more densely clustered environments \citep[e.g.,][]{2007A&A...468L..37F} can favor gamma absorption in the collective field.    


Propagation modifies the proton distribution. A typical diffusion coefficient in the interstellar medium is $D \propto E^{\delta}$, with $\delta \sim 0.3-0.6$. In the case of isotropic diffusion the power-law index of the particles would become $\alpha = \alpha + (3/2)\delta$, softening the particle spectra \citep[e.g.,][]{Aharonian}. For the canonical index $\alpha = 2$ it would be even harder to explain the observed SED. Highly anisotropic diffusion could happen in the presence of highly magnetized filaments in the region, for example. The most energetic particles could propagate anisotropicaly to a hypothetical  emission region, producing a non-trivial SED. However, given the high densities in both the localized and the extended scenarios, the low-energy particles would emit significantly before the most energetic ones have reached the putative emission region.    

\section{Discussion \& Conclusions}\label{sec:final}

In this work we analyze the gamma-ray source \emph{FS-NGC2071} that positionally coincides with a star-forming region. This region, NGC\,2071\,IR, includes different types of sources that could be responsible for the gamma-ray emission, such as discs and outflows \citep[e.g.,][]{Cheng_2022}.
Protostellar jets could be gamma-ray emitters \citep[see,][]{2021MNRAS.504.2405A}. The possibility that the gamma-ray source can be explained by extragalactic background sources was dismissed by \citet{Filocomo}. 

Assuming that the source is produced during a megra-flare in a T Tauri star, we conclude that the emission must be of hadronic nature. Based on the models and observations of the gamma-ray flares in the Sun, we proposed a localized and an extended scenario. The hadronic emission is probably the result of pion decay, we conclude that in the extended scenario the proton-to-gamma conversion is more efficient (i.e. $\tau_{pp} > 1$). 

Flares related to magnetic activity in protostars are transient events, in the case of a mega-flare it can last up to $t_{\rm f} \sim 50$\,ks \citep{Getman2021Model}. The source \emph{FS-NGC2071} time variability analysis allowed for a rather long $t_{\rm bin} = $1.75\,yr bin, the source was detected during the first bin only. The huge difference between  $t_{\rm f}$ and $t_{\rm bin}$ favors scenarios in which particles are accelerated during $t_{\rm f}$, but they emit for longer times. The extended scenario fulfills this condition.


Finally, understanding whether protostars can produce gamma-ray emission, and how, helps to search and also to identify such sources among the great fraction of cataloged unidentified gamma-ray sources in star-forming regions. 


\begin{acknowledgements}
This study was financed by the São Paulo Research Foundation (FAPESP), Brasil (Process Number 2019/05757-9). M.V.d.V. acknowledges further support from FAPESP Process Number 2020/08729-3. G.C.C. acknowledges further support from FAPESP Process Number 2022/16530-8.
\end{acknowledgements}

\bibliographystyle{aa}
\bibliography{bibliography}

\end{document}